\documentclass{article}

\usepackage{arxiv}

\usepackage[utf8]{inputenc} 
\usepackage[T1]{fontenc}    
\usepackage[hidelinks]{hyperref}
\usepackage{url}            
\usepackage{booktabs}       
\usepackage{amsfonts}       
\usepackage{nicefrac}       
\usepackage{microtype}      
\usepackage{lipsum}		
\usepackage{graphicx}
\usepackage{natbib}
\usepackage{doi}

\title{A Current Sheet With Reconnection Signatures at a Magnetosheath Jet-Driven Bow Wave}

\usepackage{authblk}

\author[1,2]{Wanxin Ouyang}
\author[1]{Binbin Tang \textsuperscript{*}}
\author[1]{Zhongwei Yang \textsuperscript{*}}
\author[3]{Shimou Wang}
\author[1]{Wence Jiang}
\author[1]{Tianran Sun}
\author[1,2]{Hui Li}
\author[1,2]{Xiaocheng Guo}
\author[3]{Jiuqi Ma}
\author[3]{Rongsheng Wang}
\author[1,2]{Chi Wang}

\affil[1]{State Key Laboratory of Solar Activity and Space Weather, National Space Science Center, Chinese Academy of Sciences, Beijing, People's Republic of China}
\affil[2]{University of Chinese Academy of Sciences, Beijing, People's Republic of China}
\affil[3]{CAS Key Lab of Geospace Environment, School of Earth and Space Sciences, University of Science and Technology of China, Hefei, People's Republic of China}

\hypersetup{
pdftitle={A template for the arxiv style},
pdfsubject={q-bio.NC, q-bio.QM},
pdfauthor={David S.~Hippocampus, Elias D.~Striatum},
pdfkeywords={First keyword, Second keyword, More},
}

\begin{document}
\maketitle

\renewcommand{\thefootnote}{}
\footnotetext{Corresponding authors: Zhongwei Yang$^{*}$ (zwyang@swl.ac.cn), Binbin Tang$^{*}$ (bbtang@swl.ac.cn)}
\renewcommand{\thefootnote}{\arabic{footnote}}  

\begin{abstract}

High-speed jets are dynamic pressure enhancements in planetary magnetosheaths that carry energy, modify magnetic field topology, and may facilitate particle energization. These jets can generate bow waves by compressing ambient plasma at their leading edges. However, the effects of jet-driven bow waves on magnetosheath current sheet properties and associated particle energization remain unclear. In this paper, Magnetospheric Multiscale (MMS) observations reveal a high-speed jet in Earth's magnetosheath that drives an earthward bow wave at its leading edge. In the compressed foot region of this bow wave, we identify a current sheet showing ion-coupled magnetic reconnection signatures, including electron and ion flows, electron energization, Ohmic heating, Hall field signatures, and rapid changes in magnetic topology and electron velocity distribution functions. These results shed new light on the role of jet-driven magnetosonic compression in thin current sheet formation, reconnection-related energy conversion, and particle energization in planetary sheath regions and compressed solar wind.
\end{abstract}


\section{Introduction}

The complex dynamical environment within the magnetosheath \citep{Goncharov2020,Jiang2025} fosters a variety of transient structures, among which high-speed jets (HSJs), as defined by \citet{Hietala2009}, represent a significant transient structure. HSJs typically manifest as localized enhancements in dynamic pressure or transient ion flux and frequently emerge downstream of the quasi-parallel shock \citep{Burgess2005}, a behavior closely linked to the high sensitivity of magnetosheath plasma to upstream solar wind conditions \citep{Ma2020,Watari2005,Farrugia2014,Pi2022,Plaschke2013,Koller2023}. HSJs are thought to originate from shock nonstationarity \citep{Moullard2006,Johlander2016,Yang2016,Yang2020a,Yang2020b,Turner2021,Johlander2022} at quasi-parallel shocks, including shock ripples \citep{Hietala2012} and shock self-reformation \citep{Raptis2022}, as well as from interactions between upstream solar wind structures and the bow shock \citep{Archer2012,Suni2023,Raptis2025}.

HSJs can have significant geomagnetic effects. They can propagate deep into the magnetosheath and drive magnetopause distortions on Earth-radius scales \citep[e.g.,][]{Chen2021,Guo2024,Ma2024}, and they may be related to throat auroras \citep{Han2018}. The sheath jet phenomenon is supported by various local hybrid simulations \citep{Hao2016,Preisser2020,Tinoco2022,Blanco2023,Gingell2023}, global hybrid modeling \citep{Karimabadi2014,Guo2022,Yang2024,Fatemi2024}, and recent fully kinetic simulations \citep{Ouyang2024,Zhou2026}. \citet{Liu2019} first reported that, by compressing plasma, HSJs generate bow waves (BWs) at their leading edges, characterized by localized enhancements of the magnetic field and ion density. These BWs can further accelerate electrons \citep{Liu2020a,Liu2020b,Vuorinen2022}, providing a potential channel for energy conversion and particle energization in the magnetosheath. However, the microphysical kinetic processes initiated by HSJs during their propagation in the magnetosheath remain poorly understood and require further investigation.

HSJs are major carriers of energy flux and momentum, playing a key role in energy release processes in the magnetosheath and at the magnetopause \citep{Karimabadi2014,Omelchenko2021,Krämer2025,Roberts2025}. Previous studies have shown that current sheets can coexist with HSJs and flux ropes in the magnetosheath \citep{Eriksson2016,Wang2021a}. \citet{Hietala2018} showed that when a magnetosheath HSJ impacts the dayside magnetopause, it can modify the local magnetic field configuration and lead to local current sheet thinning, even facilitating magnetic reconnection at the magnetopause. This study established a direct link between HSJs and current sheet evolution. A natural expectation is that, while an HSJ propagates downstream before reaching the magnetopause, its strong dynamic pressure may likewise create favorable conditions for current sheet formation and thinning by compressing curved background magnetic field lines \citep{Vuorinen2021}. However, whether reconnection signals can be observed in HSJ associated magnetosheath current sheets remains unclear.

Motivated by these open questions, we investigate a case of a current sheet associated with an HSJ observed by the Magnetospheric Multiscale (MMS) mission on 24 December 2015, focusing on the role of HSJ-driven bow-wave compression. The paper is organized as follows: Section 2 describes the data used in this study and the criteria for identifying different magnetosheath structures. Section 3 presents the analysis of the HSJ, BW, and current sheet, as well as particle energization processes within this region. Section 4 discusses the current sheet formation and summarizes the main results.

\section{Data and Methods}

Data used in this study are primarily obtained from the MMS \citep{Burch2016a}. Ion and electron moment data are provided by the Fast Plasma Investigation (FPI) \citep{Pollock2016}. Low-resolution FPI ion moments, with a time resolution of 4.5 s, are used for HSJ identification, while high-resolution FPI ion and electron moments, with time resolutions of 150 and 30 ms, respectively, are used to analyze the BW and magnetic reconnection event. Magnetic and electric field data are obtained from the Fluxgate Magnetometer (FGM) \citep{Russell2016} and Electric Double Probe (EDP) \citep{Ergun2016,Lindqvist2016} at sampling rates of 128 and 8192 Hz, respectively. Upstream solar wind data are obtained from the NASA OMNI 1-minute resolution dataset \citep{King2005}, which has been time shifted to the bow shock nose.

In this study, the magnetosheath dynamic pressure $P_{\mathrm{d,msh}} = \rho_{\mathrm{msh}} V_{\mathrm{msh}}^{2}$ \citep{Archer2013} is employed as the key parameter for identifying HSJ events, where $\rho_{\mathrm{msh}}$ and $V_{\mathrm{msh}}$ denote the magnetosheath mass density and ion bulk speed, respectively. To enable accurate and automated selection, we establish appropriate threshold criteria. Following the method of \citet{Plaschke2013}, $P_{\mathrm{d,msh}} > 0.5 \left\langle P_{\mathrm{d,sw}} \right\rangle_{\mathrm{5~min}}$ is adopted as one of the threshold criteria, where angular brackets denote temporal averages and the subscript specifies the averaging interval. Therefore, $\left\langle P_{\mathrm{d,sw}} \right\rangle_\mathrm{5~min}$ represents the 5-minute average of the upstream solar wind dynamic pressure $P_{\mathrm{d,sw}}$. The 5-minute temporal average is used to account for the propagation delay of plasma from the bow shock to the MMS spacecraft locations within the magnetosheath \citep{Plaschke2020}. This criterion helps prevent false detections resulting from global enhancements in the solar wind dynamic pressure. Additionally, in accordance with \citet{Archer2013}, a second threshold is introduced, $P_{\mathrm{d,msh}} > 2 \left\langle P_{\mathrm{d,msh}} \right\rangle_{\mathrm{20~min}}$, where $\left\langle P_{\mathrm{d,msh}} \right\rangle_{\mathrm{20~min}}$ represents the 20-minute average of the magnetosheath dynamic pressure. The 20-minute averaging window is substantially longer than the duration of HSJs and also greater than their typical recurrence timescale, allowing a stable background level to be determined \citep{Archer2012,Plaschke2018}. This condition helps to avoid the propagation delays inherent in data measured at the L1 point and improves the applicability across different magnetosheath regions \citep{Plaschke2018}. The start and end times of the event are defined by the crossings of the threshold $P_{\mathrm{d,msh}} = 2 \left\langle P_{\mathrm{d,msh}} \right\rangle_{\mathrm{20~min}}$.

To determine whether an HSJ drives BW formation, we adopt the criteria proposed by \citet{Liu2020b}. The time of maximum dynamic pressure within the HSJ is defined as $t_{\mathrm{0}}$. The maximum ion velocity $V_{\mathrm{i,max}}$, maximum ion density $N_{\mathrm{i,max}}$, and maximum magnetic field strength $B_{\mathrm{max}}$ are extracted within the interval $t_{\mathrm{0}} \pm 5~\mathrm{s}$. This short time interval ($t_{\mathrm{0}} \pm 5~\mathrm{s}$) is adopted to ensure that the enhancements in magnetic field strength and ion density occur nearly simultaneously and are therefore representative of a fast-mode compression. The local fast wave speed $V_{\mathrm{f}}$ is calculated over $t_\mathrm{0} \pm 10~\mathrm{s}$ to ensure that this speed is derived from plasma conditions in the vicinity of the compression region. $V_{\mathrm{f}}$ is estimated as $V_{\mathrm{f}} \approx \sqrt{V_{\mathrm{A}}^2+C_\mathrm{s}^2}$, where $V_{\mathrm{A}}$ and $C_{\mathrm{s}}$ are the local Alfvén speed and sound speed, respectively. Background magnetosheath parameters are defined by averages over $[t_{\mathrm{0}} - 120~\mathrm{s}, t_{\mathrm{0}} - 20~\mathrm{s}]$, including the average ion velocity $V_{\mathrm{i,avg}}$, average ion density $N_{\mathrm{i,avg}}$, and average magnetic field $B_{\mathrm{avg}}$. This interval helps minimize contamination of the background parameters by the HSJ and BW. The HSJ event is identified as driving a BW if all of the following conditions are satisfied: (1) $V_{\mathrm{i,max}} > V_{\mathrm{f}}$; (2) $|V_{\mathrm{i,max}} - V_{\mathrm{i,avg}}| > 0.4|V_{\mathrm{i,avg}}|$; (3) $N_{\mathrm{i,max}} / N_{\mathrm{i,avg}} > 1.2$; (4) $B_{\mathrm{max}} / B_{\mathrm{avg}} > 1.2$. Here, condition (1) is used to determine whether the HSJ is supermagnetosonic. Conditions (2)–(4) are used to identify a supermagnetosonic magnetosheath HSJ that has sharp velocity transitions with density and field strength enhancements at its leading edge \citep{Liu2020b}.

\section{Results}

\subsection{High-speed Jet and Bow Wave}

We analyze observations from the MMS1 spacecraft between 05:17:03 and 05:19:58 UT on 24 December 2015. Figure 1a displays the positions of the four MMS satellites (MMS1 \textendash ~MMS4), where the bow shock model (red dashed curve; \citealp{Farris1994}) and the magnetopause model (blue dashed curve; \citealp{Shue1997}) are determined from upstream solar wind conditions. All four spacecraft were located in the magnetosheath during this interval. Figures 1b and 1c show their relative positions in the $X$-$Y$ plane and $X$-$Z$ plane in geocentric solar ecliptic (GSE) coordinates, respectively. The spacecraft separation is approximately $30~\mathrm{km}$, comparable to the ion inertial length ($d_{\mathrm{i}}$). Using an ion density $N_{\mathrm{i}} \approx 36.6~\mathrm{cm^{-3}}$, $d_{\mathrm{i}}$ is estimated to be $37.7~\mathrm{km}$. This configuration enables studies at ion kinetic scales. Given the small spacecraft separations, their measurements exhibit consistent trends, as illustrated by the similar ion densities in Figure 2c. Therefore, we primarily present the MMS1 observations in the following analysis.

Figure 2a presents magnetic field observations. Between 05:19:10 and 05:19:35 UT, the magnetic field strength increased by about $20~\mathrm{nT}$ relative to the ambient magnetosheath. During the same interval, the anti-sunward ion velocity in the Geocentric Solar Ecliptic (GSE) coordinate system (black curve in Figure 2b) increased significantly, with a peak enhancement of $\sim 165~\mathrm{km/s}$, together with a simultaneous increase in ion density (Figure 2c). The density enhancement, approximately 86\% above the background magnetosheath level, is more pronounced than the velocity change. These behaviors agree with the findings of \citet{Archer2013}, who found that HSJs exhibiting density increases greater than 40\% are often associated with magnetic field enhancements. Meanwhile, both the perpendicular and parallel ion temperatures decreased markedly (Figure 2d), accompanied by reduced anisotropy, indicating that the plasma within the HSJ is cooler than the surrounding magnetosheath \citep{Karlsson2015,Raptis2020}. As shown in Figure 2e, the dynamic pressure exhibits a peak, exceeding both 0.5 times the mean upstream solar wind dynamic pressure (blue dashed line) and twice the background magnetosheath dynamic pressure (magenta dashed line), providing clear evidence for an HSJ. Using $P_{\mathrm{d,msh}} = 2 \left\langle P_{\mathrm{d,msh}} \right\rangle_{\mathrm{20~min}}$ to define the HSJ interval, the event is highlighted in yellow in Figure 2. Finally, Figure 2f displays the ion energy flux. Within the HSJ, the ion flux is enhanced near $1~\mathrm{keV}$, suggesting that ions inside the HSJ are less thermalized than those in the ambient magnetosheath \citep[e.g.,][]{Eriksson2016}.

To further examine this event, Figure 3 shows burst-mode observations from MMS1 between 05:18:57 and 05:19:36 UT. In the region $\mathrm{I}$ (05:19:07 \textendash ~05:19:12 UT, cyan shading), the magnetic field (Figure 3a) increases from a background level of $\sim 32~\mathrm{nT}$ to a peak value of $\sim 52~\mathrm{nT}$, while the ion density (black curve in Figure 3d) rises from $\sim 31~\mathrm{cm^{-3}}$ to $\sim 60~\mathrm{cm^{-3}}$. The maximum ion speed (Figure 3b) reaches $\sim 266~\mathrm{km/s}$, exceeding the local fast wave speed of $\sim 263~\mathrm{km/s}$, estimated over $t_0 \pm 10~\mathrm{s}$. These values satisfy the BW identification criteria proposed by \citet{Liu2020b}, indicating that this structure is an HSJ-driven bow wave. In Figure 3, the HSJ and BW intervals are marked in yellow and cyan, respectively (with the overlapping portion shown in green). The temporal resolutions of the magnetic field, ion density, and electron density measurements are $\sim7.8~\mathrm{ms}$, $150~\mathrm{ms}$, and $30~\mathrm{ms}$, respectively. Both the ion and electron density peaks lag the magnetic field peak by approximately $1.7~\mathrm{s}$ in region $\mathrm{I}$, which is substantially longer than the temporal resolutions of the measurements and can therefore be reliably resolved. This observation is consistent with the 2-D local hybrid simulation results \citep{Ren2024b}, suggesting that magnetic field compression precedes density accumulation during BW formation.

In the region $\mathrm{II}$ (05:19:09.2 \textendash ~05:19:10.5 UT, marked by two black dashed lines) ahead of the HSJ, all three magnetic field components ($B_{x}$, $B_{y}$, and $B_{z}$) reverse. The magnetic field reversal occurs at approximately 05:19:09.8 UT and is accompanied by a pronounced negative enhancement in the y component of the ion velocity ($V_{\mathrm{i}y}$), reaching $174~\mathrm{km/s}$. The electron velocity (Figure 3c) shows a stronger response during the same period. Specifically, the electron velocity ($V_{\mathrm{e}y}$) rapidly increases from $\sim 36~\mathrm{km/s}$ to $\sim 330~\mathrm{km/s}$ at 05:19:09.3 UT, followed by a rapid reversal to approximately $-310~\mathrm{km/s}$. In addition, the ion temperature exhibits apparent variations, with a decrease in the perpendicular temperature and an increase in the parallel temperature (Figure 3e). This trend leads to the ion temperature briefly becoming more isotropic. The electron energy flux spectrum (Figure 3h) also shows an enhancement in the $250$ \textendash ~$500~\mathrm{eV}$ range, indicating a possible energization of electrons in the vicinity.

The sharp magnetic field reversal over a short timescale suggests the presence of a current sheet structure embedded in the foot region of the HSJ-driven bow wave, accompanied by significant ion and electron flows, as well as signatures of possible electron energization. To further analyze the properties of this current sheet and investigate the associated electron energization process, we transform the MMS1 measurements in the region $\mathrm{II}$ into the local current coordinate system for detailed analysis.

\subsection{Current Sheet Properties and Electron Energization}

Figure 4 presents the observations in the local current coordinate system. This coordinate system is established by a hybrid method \citep{Phan2018}. The normal direction $\mathbf{N}$ of the current sheet is calculated by 
the formula $\mathbf{N} = (\mathbf{B}_1 \times \mathbf{B}_2) / 
|\mathbf{B}_1 \times \mathbf{B}_2|$, where $\mathbf{B}_1$ and $\mathbf{B}_2$ 
are the average magnetic field vectors on the two sides of 
the current sheet, respectively. The $\mathbf{M}$ direction, representing the out-of-plane direction of the current sheet, is given by $\mathbf{M} = \mathbf{N} \times \mathbf{L_{\mathrm{0}}}$, where $\mathbf{L}_{\mathrm{0}}$ is the direction of maximum variance obtained from the minimum variance analysis \citep{Sonnerup1998} applied to the magnetic field data from 05:19:09.0 UT to 05:19:10.5 UT. The $\mathbf{L}$ direction is then determined as $\mathbf{L} = \mathbf{M} \times \mathbf{N}$, representing the principal magnetic field variation direction within the current sheet. The unit vectors of this coordinate system, constituting the transformation matrix relative to the GSE coordinate system, are as follows: $\mathbf{L} = [-0.22,0.95,0.24]_{\mathrm{GSE}}$, $\mathbf{M} = [-0.11,0.22,-0.97]_{\mathrm{GSE}}$, $\mathbf{N} = [-0.97,-0.24,0.05]_{\mathrm{GSE}}$. 

The timing method \citep{Schwartz1998} indicates that the current sheet propagated with a velocity of $130.6~\mathrm{km/s}$ along $[-0.05,-0.19,0.98]_{\mathrm{LMN}}$. The propagation direction is almost aligned with the $\mathbf{N}$ direction, indicating that the normal direction obtained here is appropriate. Since the $+\mathbf{N}$ direction is nearly aligned with the $-\mathbf{X_{\mathrm{GSE}}}$ direction that corresponds to the earthward direction, this implies that the current sheet propagates earthward, consistent with the motion direction of the HSJ flow. Based on a current sheet crossing from 05:19:09.2 to 05:19:10.5 UT (marked between two black dashed lines), the calculated velocity along the $+\mathbf{N}$ direction is approximately $128~\mathrm{km/s}$, allowing an estimation of the current sheet half-width to be about $83.2~\mathrm{km}$, approximately 2.2 $d_{\mathrm{i}}$. Considering the propagation direction, it is likely that MMS1 traversed the current sheet along the $-\mathbf{N}$ direction. Figure 4a shows the observed current sheet embedded in the magnetosonic compression foot structure of the HSJ-driven bow wave. In addition, the total pressure within the interval is approximately balanced (Figure 4c) and is composed of magnetic pressure and plasma thermal pressure.

Figure 4d shows the three components of the magnetic field in the LMN coordinate system. In this current sheet (region $\mathrm{II}$), the magnetic field component $B_{\mathrm{L}}$ changes from approximately $-50~\mathrm{nT}$ to about $57~\mathrm{nT}$ accompanied by a negative excursion of $B_{\mathrm{M}}$ (the blue curve). The background $B_{\mathrm{M0}}$ value is about $-30~\mathrm{nT}$, corresponding to a guide field strength $B_{\mathrm{M0}} / B_{\mathrm{L0}}$ of approximately 0.78, and the magnetic shear angle is roughly $99~^\circ$, indicating that this event may occur in the presence of a strong guide field. The blue dashed line shows the variation of  $B_{\mathrm{M}}-B_{\mathrm{M0}}$. During this interval, $B_{\mathrm{M}}-B_{\mathrm{M0}}$ gradually decreases from an average of about $15~\mathrm{nT}$ to approximately $-21~\mathrm{nT}$ and then recovers to about $21~\mathrm{nT}$. It is noteworthy that the region of negative enhancement lasts a longer duration, exhibiting a unique Hall magnetic field structure expected under a strong guide field \citep{Huang2014,Oieroset2016}. Earlier full PIC simulations of guide-field magnetic reconnection showed that this intermediate quasi-unipolar $B_{\mathrm{M}}$ structure is similar to the early-stage $B_{\mathrm{M}}$ morphology in guide-field Harris current-sheet reconnection \citep{Pritchett2004,Huang2012} or guide-field force-free reconnection \citep{Zhou2015,Fan2016}.

The black curve in Figure 4e represents the electron velocity in the $\mathbf{L}$ direction $V_{\mathrm{eL}}$. On the side where $B_{\mathrm{L}} < 0$, $V_{\mathrm{eL}}$ first exhibits a short-duration positive enhancement, peaking at $318~\mathrm{km/s}$, followed by a weaker negative flow of approximately $-94~\mathrm{km/s}$, indicating a bidirectional flow pattern. On the side where $B_{\mathrm{L}} > 0$, it shows a longer-lasting negative variation, with a maximum magnitude of approximately $-266~\mathrm{km/s}$. This pronounced asymmetry is consistent with simulation results reported by \citet{Huang2010}, which show that under the guide field, strong electron inflow is only along one pair of separatrices, while electron outflows occur along magnetic field lines inside the separatrices on both sides. 

During the same interval, we also observe unilaterally enhanced negative ion flows (Figure 4f, background flow removed). Although the ion response is distinctly weaker than that of the electron response, its maximum flow velocity along the $\mathbf{L}$ direction ($V_{\mathrm{iL}} \approx -136~\mathrm{km/s}$) is comparable to, and slightly exceeds, the background ion Alfvén speed ($V_{\mathrm{A}} \approx 132.7~\mathrm{km/s}$; estimated from 05:17:15 \textendash ~ 05:18:55 in the undisturbed magnetosheath). This behavior is consistent with ion-scale dynamic signatures expected in the current sheet related to reconnection \citep{Huang2014}.

Figure 4g shows the current density estimated using the curlometer method \citep{Dunlop1988}. The results show that the current density component $J_{\mathrm{L}}$ reverses its sign within the current sheet, accompanied by a significant current $J_{\mathrm{M}}$. The highest value of $J_{\mathrm{M}}$, $-0.9~\mathrm{\mu A/m^2}$, is observed in the center of the current sheet. 

The current density is also independently derived from the FPI measurements using $\mathbf{J} = N_{\mathrm{e}}(\mathbf{V}_{\mathrm{i}}-\mathbf{V}_{\mathrm{e}})$. Due to the different time resolutions of the ion and electron data, the ion data are interpolated to the electron sampling times, and the resulting current density is shown in Figure 4h. The current density profiles derived from the two methods show similar variations, supporting the reliability of the current density estimate using the curlometer method. 

In the presence of a guide field, the electric field $E_{\mathrm{M}}$ can generate a parallel electric field component that typically exhibits opposite signs on two sides of the current sheet \citep{Norgren2025}. Figure 4l shows the zoomed-in view of the parallel electric field measurements. The parallel electric field is positive on one side where $B_{\mathrm{L}} < 0$ and negative on the opposite side, with amplitudes exceeding the instrumental uncertainty (blue dashed lines).

The energy conversion rate $\mathbf{J} \cdot \mathbf{E}^{\prime}$ describes the energy conversion between the electromagnetic field and particles \citep{Zenitani2011,YangY2024}. Here, $\mathbf{E}^{\prime}$ represents the electric field in the electron rest frame, calculated via $\mathbf{E} + \mathbf{V}_{\mathrm{e}} \times \mathbf{B}$. The energy conversion rate $\mathbf{J} \cdot \mathbf{E}^{\prime}$ is calculated point by point after interpolating all relevant quantities to the electron sampling times. As shown in Figure 4i, the energy conversion rate (the black curve) is significantly enhanced (approximately $4~\mathrm{nW/m^3}$) inside the current sheet. The current density used to calculate the energy conversion rate is derived from the FPI method. Although several sharp peaks appear during this process, the value remains predominantly positive overall, revealing a continuous transfer of energy from the magnetic field to the electrons. Furthermore, the curves for $\mathbf{J}_{\mathrm{par}} \cdot \mathbf{E}_{\mathrm{par}}^{\prime}$ (blue curve) and $\mathbf{J} \cdot \mathbf{E}^{\prime}$ almost coincide, demonstrating that this positive energy conversion rate is primarily contributed by the field-aligned component $\mathbf{J_{\mathrm{par}}} \cdot \mathbf{E_{\mathrm{par}}^{\prime}}$. This positive $\mathbf{J_{\mathrm{par}}} \cdot \mathbf{E_{\mathrm{par}}^{\prime}}$ is also consistent with a significant increase of the electron parallel temperature $T_{\mathrm{epar}}$ (black line) in Figure 4j, suggesting effective electron heating in this current sheet.

A notable feature is that in region $\mathrm{II}$, $T_{\mathrm{epar}}$ exhibits two distinct peaks (marked in Figure 4j), thereby dividing region $\mathrm{II}$ into regions A and B (the red represents region A, and the blue represents region B). Although $T_{\mathrm{epar}}$ is enhanced in both regions, the corresponding electron pitch angle distributions (Figure 4k) show marked differences: region A shows strong enhancement near $180~^{\circ}$ and depletion near $0~^{\circ}$, while region B displays bidirectional enhancements at both $0~^{\circ}$ and $180~^{\circ}$. The electron flow asymmetry on the two sides of the current sheet under guide-field reconnection is consistent with the results of previous full PIC simulations \citep{Huang2010,Huang2012}. To investigate these differences in more detail, we use data from the A (05:19:09.4 $\pm$ $0.2~\mathrm{s}$) and B (05:19:10.4 $\pm$ $0.2~\mathrm{s}$) regions, respectively, to compute their averaged electron velocity distribution functions. These are then compared with the averaged velocity distribution functions from the background interval (05:19:08.4 $\pm$ $0.2~\mathrm{s}$).

Figures 5a \textendash ~5c compare the averaged electron velocity distribution functions in the parallel, anti-parallel, and perpendicular directions within region A (red curves) against the background curves (black curves). In the anti-parallel direction, it is enhanced across the entire $50$ \textendash ~$550~\mathrm{eV}$ energy range. In the parallel direction, enhancement occurs only at lower energies ($<250~\mathrm{eV}$). In contrast, the perpendicular value remains nearly unchanged relative to the background. This distribution feature is consistent with the pitch angle distributions presented in Figure 4k. A possible explanation for this ``unidirectional enhancement'' pattern is that the positive parallel electric field (Figure 4l) preferentially accelerates electrons in the anti-parallel direction, leading to electron parallel acceleration. Similar acceleration mechanisms have been reported in previous simulations \citep{Pritchett2004,Pritchett2006} and spacecraft observations \citep{Eastwood2018,Liu2020c}.

Figures 5d \textendash ~5f present a comparison of the averaged electron velocity distribution functions in the parallel, anti-parallel, and perpendicular directions within region B (blue curves) of the current sheet with the background curves (black curves). Unlike region A, all three directions exhibit enhancements in the $250$ \textendash ~$550~\mathrm{eV}$ energy range, with the strongest increase in the parallel direction, followed by the anti-parallel direction. The overall parallel heating is more pronounced than that observed in region A, and this enhancement is evident even from approximately $100~\mathrm{eV}$. This characteristic aligns with the ``bidirectional enhancement'' feature of the electron pitch angle distribution in the $250$ \textendash ~$550~\mathrm{eV}$ range within region B.

A further comparison of Figures 4d, 4j, and 4k shows that the transition region between regions A and B nearly coincides with the time when $B_{\mathrm{M}} - B_{\mathrm{M0}} \approx 0$. This suggests that the asymmetric electron energization process may be associated with variations in the local magnetic field configuration, particularly the $B_{\mathrm{M}}$ component, which may modify the electron acceleration characteristics. This effect is also reflected in the 2D electron velocity distribution functions (Figures 5g and 5h).

Taken together, these observations suggest that the current sheet at the foot region of the HSJ-driven bow wave exhibits several signatures associated with magnetic reconnection. Although these signals are relatively weak and do not provide sufficient evidence to definitely establish that reconnection is actively occurring, the observations indicate a magnetic connection between the two sides of the current sheet, along with plasma transport across it. This point will be discussed in the next section. In this context, the local magnetic field geometry likely plays an important role in accelerating electrons and facilitating the transfer of energy from electromagnetic fields to electron kinetic and thermal energy.

\section{Discussion and Conclusions}

\subsection{Discussion} 

The formation of this current sheet is likely associated with the compressional effect of the HSJ-driven BW. The pronounced velocity difference between the decelerated BW ($v_{\mathrm{ix}} \approx -120~\mathrm{km/s}$) and the persistently fast HSJ ($v_{\mathrm{ix}} \approx -240~\mathrm{km/s}$), together with their largely aligned flow directions, suggests that compression dominates over velocity shear at the BW foot. Such compression can locally enhance and bend the magnetic field as suggested in previous hybrid simulations \citep{Karimabadi2014,Ren2024b}, thereby favoring the formation and thinning of a current sheet. Other possibilities cannot be fully excluded, including an upstream solar-wind current sheet or a structure generated by bow shock compression. The observed ion flow speed is comparable to the Alfvén speed in the ambient magnetosheath plasma (Figure 4f), suggesting that part of the magnetic energy is converted into the kinetic energy of plasma outflows. In addition, a Walén test was performed using the high-resolution MMS data within 05:19:09--05:19:10.8 UT. The Walén relation predicts correlated or anticorrelated changes in the tangential velocity and magnetic field components across the magnetosheath edge of the rotational discontinuity \citep{Paschmann1979}. The Walén test result (not shown here) indicates a relatively strong linear correlation ($\sim 0.89$) but a low slope ($\sim 0.37$). This may be because the spacecraft crossed a localized region that was highly disturbed and compressed by the HSJ-driven bow wave, rather than an ideal reconnection exhaust. Thus, the flow change across the current sheet within the BW foot does not satisfy the ideal Walén relation.

Although the MMS spacecrafts did not directly cross an X-line or diffusion region, the thin current sheet exhibits several sub-ion scale signatures commonly associated with magnetic reconnection. In particular, the electron velocity distribution functions in the $250$--$550~\mathrm{eV}$ range show distinct variations across the current sheet (Figure 6). Region A exhibits an anti-parallel enhancement, whereas region B shows bidirectional enhancements; the transition region near $\mathbf{B}_{\mathrm{L}} \approx 0$ contains features from both sides. This behavior suggests that electrons from both sides of the current sheet can access the transition region, suggesting a rapid change in magnetic connectivity across the sheet. Therefore, while the present case does not provide evidence for reconnection at an X-line, it indicates that the HSJ-driven compression produces a thin current sheet with reconnection signatures: rapidly varying magnetic topology and electron mixing \citep{Daughton2014}. As the HSJ propagates deeper into the magnetosheath, continued compression may further thin the current sheet and create conditions favorable for reconnection onset \citep{Hietala2018}.

\subsection{Conclusions} 

Based on the above analysis, we conclude that the current sheet observed by MMS on 24 December 2015 may be induced by a magnetosheath HSJ. The main results are summarized as follows:

(1) During an outward traversal of the magnetosheath, the MMS spacecraft observed a magnetosheath HSJ, with the interval of enhanced dynamic pressure lasting for more than 20 seconds. The magnetosheath remained relatively quiescent both before and after the HSJ interval, making this event well suited for examining the impact of HSJs on magnetosheath structures. At the leading edge of the HSJ, a BW is generated, which represents a magnetosonic compressional structure. Across this transition, pronounced jumps are observed in the bulk plasma flow velocity, density, and magnetic field.

(2) High-resolution MMS observations further reveal the presence of a current sheet embedded within the compressed foot region of the HSJ-driven BW. As the HSJ propagates earthward at high speed, the magnetic field is significantly compressed, leading to the formation of the current sheet. This process is illustrated in Figure 7. 

(3) Observations indicate that this event exhibits several signatures commonly associated with magnetic reconnection, as well as electron energization processes correlated with magnetic field variations. These reconnection signatures are characterized by super-Alfvénic electron and ion flows, the Hall magnetic field, and the parallel electric field component. Although neither the Walén test result nor the estimated current sheet thickness provides sufficient evidence for active magnetic reconnection, the electron velocity distribution functions suggest that the current sheet is magnetically connected.

In summary, this study provides MMS observations of a current sheet associated with an HSJ and suggests that HSJ-driven compression may facilitate magnetic reconnection in the magnetosheath by reducing the current sheet thickness, similar to the effect reported at the magnetopause \citep{Hietala2018}. This physical scenario associated with high-speed jets is supported by various hybrid simulations \citep{Hao2016,Tinoco2022,Gingell2023,Yang2024} and fully kinetic simulations \citep{Ouyang2024,Zhou2026}. The life-cycle evolution of such high-pressure transients and their causal connection with magnetosheath reconnection require further confirmation through statistical observations and numerical simulations under realistic conditions. The case study in this work provides new insights into possible energy dissipation and particle acceleration processes in planetary sheath environments and potentially in the heliosheath.

\section*{Conflict of Interest}
\addcontentsline{toc}{section}{Conflict of Interest}
\noindent
The authors declare no conflicts of interest relevant to this study.

\section*{Open Research}
\addcontentsline{toc}{section}{Open Research}
\noindent
The observational data from the MMS spacecraft are publicly available at https://lasp.colorado.edu/mms/sdc/. The OMNI data are available at https://cdaweb.gsfc.nasa.gov/.

\section*{Acknowledgments}
\addcontentsline{toc}{section}{Acknowledgments}
\noindent
We are grateful to H. Hietala at Queen Mary University of London for valuable suggestions. This work is supported by the National Key R\&D Program of China (2025YFF0512102, 2021YFA0718600), the National Natural Science Foundation of China (42150105, 42188101 and 42274210), and the Specialized Research Fund for State Key Laboratories of Solar Activity and Space Weather. We gratefully acknowledge the MMS team for providing data and support (https://lasp.colorado.edu/mms/sdc/). Furthermore, we acknowledge the use of OMNI data from NASA CDAWeb (https://cdaweb.gsfc.nasa.gov/).

\clearpage




\begin{figure}
\noindent\includegraphics[width=\textwidth]{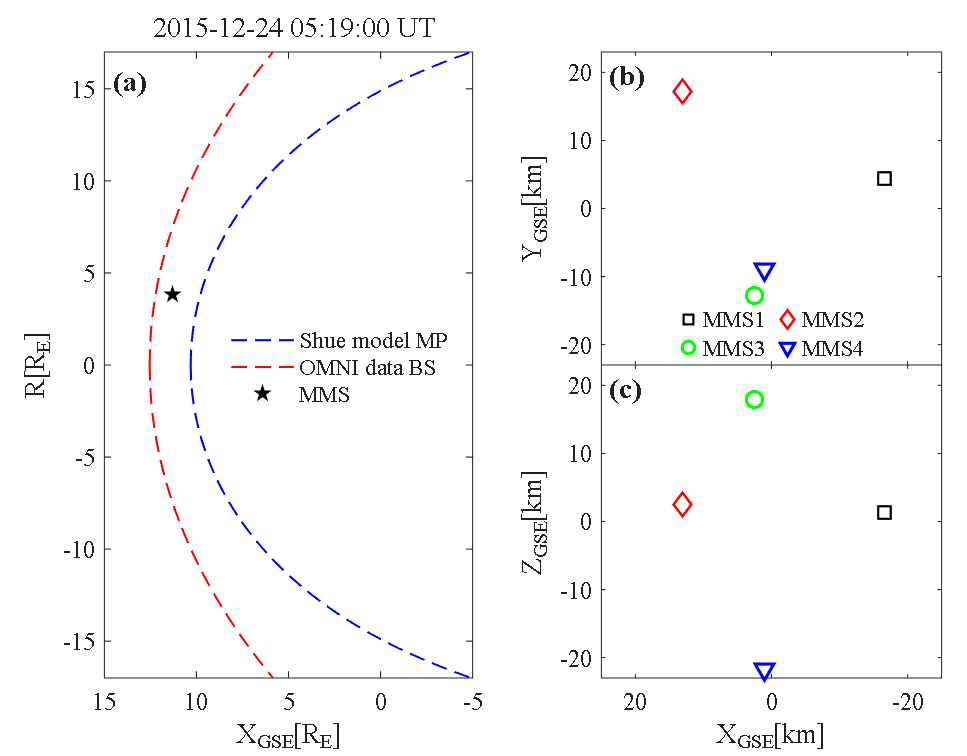}
\caption{Spatial positions of the Magnetospheric Multiscale (MMS1 \textendash ~4)  spacecraft at 05:19:00 UT on 24 December 2015. (a) MMS location relative to Earth's bow shock (red dashed) and magnetopause (blue dashed). The black star is the spacecraft position at 05:19:00 UT. (b)–(c) Configuration of the four spacecraft in GSE coordinates.}
\label{fig:fig1}
\end{figure}
\clearpage

\begin{figure}
\noindent\includegraphics[width=\textwidth]{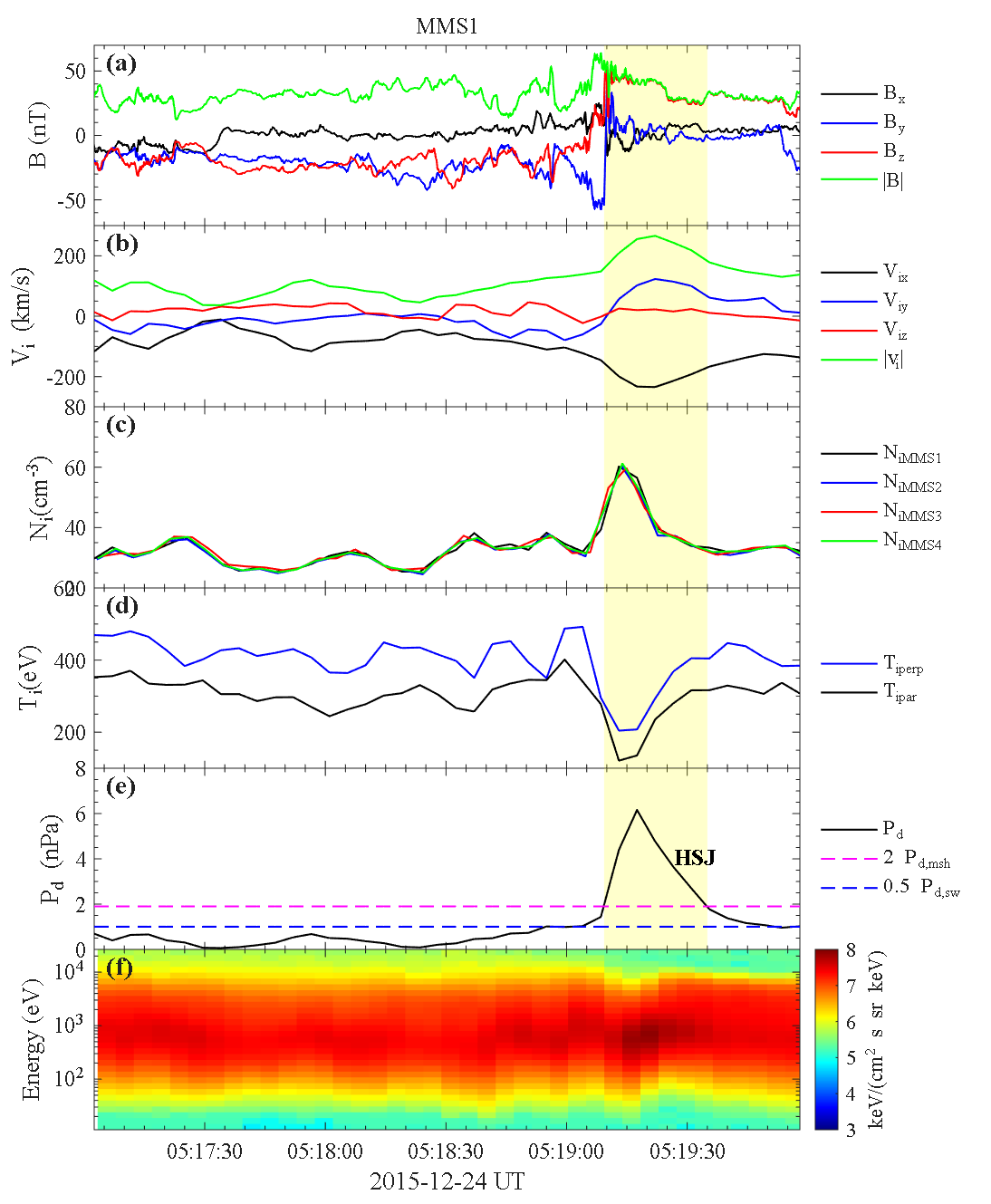}
\caption{Overview of a magnetosheath HSJ event on 24 December 2015. (a)–(f) Magnetic field, ion bulk velocity, ion number density, ion temperature, ion dynamic pressure (HSJ interval is shaded), and ion energy flux spectrum.}
\label{fig:fig2}
\end{figure}
\clearpage

\begin{figure}
\noindent\includegraphics[width=\textwidth]{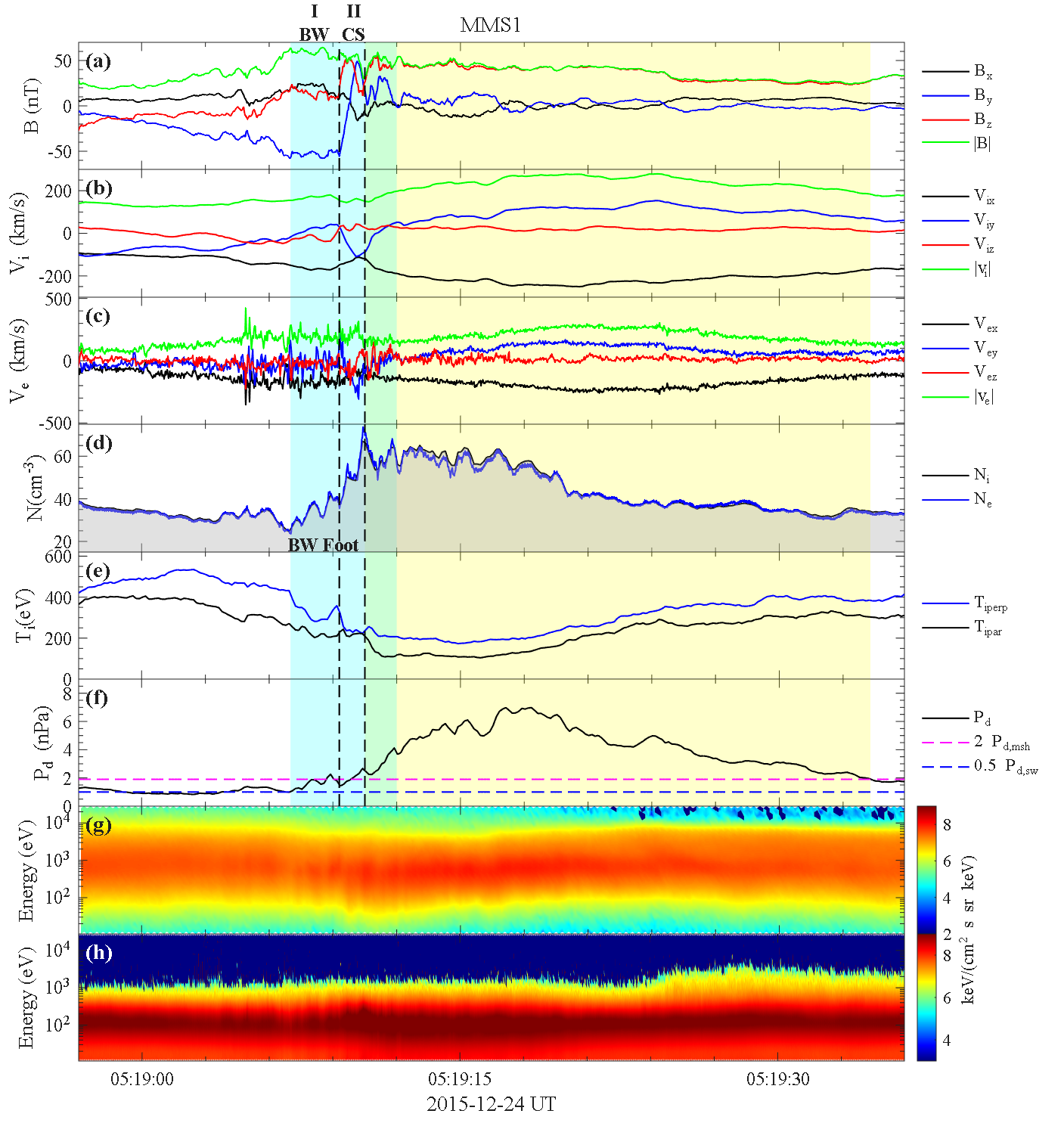}
\caption{High-resolution measurements of the HSJ-driven BW observed by MMS1. Panels from top to bottom show (a) magnetic field, (b)–(c) ion and electron bulk velocity, (d) ion and electron number density, (e) ion temperature, (f) ion dynamic pressure, and (g)–(h) ion and electron energy flux spectra, respectively. The BW (region I) is highlighted by cyan shading, and the current sheet (region II) is bounded by two black dashed lines at the BW foot.}
\label{fig:fig3}
\end{figure}
\clearpage

\begin{figure}
\noindent\includegraphics[width=\textwidth]{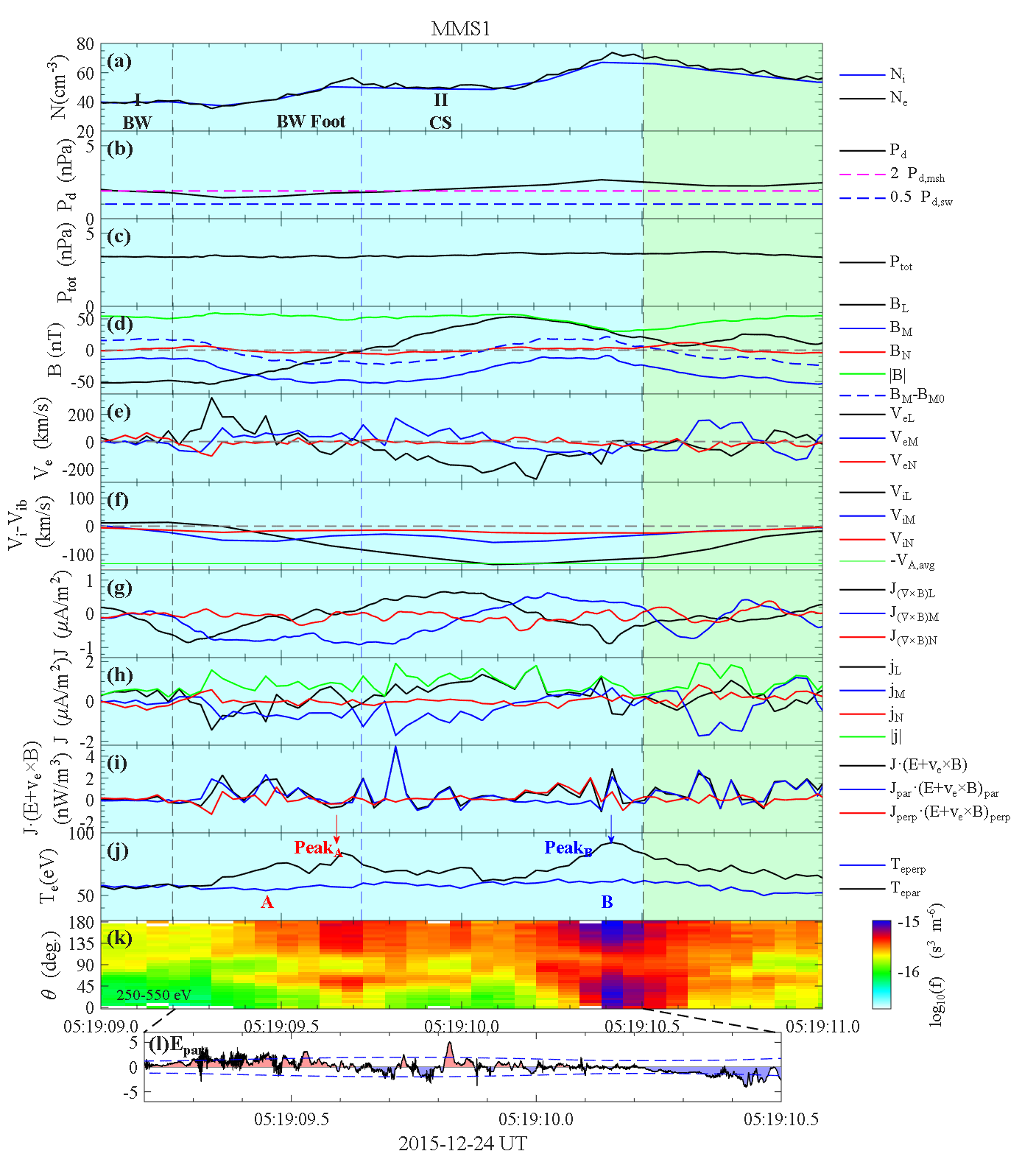}
\caption{Expanded view of the HSJ-driven compressed current sheet. Panels show (a) ion and electron number densities, (b) ion dynamic pressure, (c) total pressure, (d) magnetic field, (e) electron bulk velocity, (f) ion bulk velocity (background removed), (g) current density (calculated by curlometer method), (h) current density (calculated by FPI measurements), (i) $\mathbf{J} \cdot (\mathbf{E}+\mathbf{V}_\mathrm{e} \times \mathbf{B})$, (j) electron temperature, and (k) electron pitch-angle distribution (250–550 eV). Panel (l) shows the parallel electric field in the current sheet. The center of the current sheet is marked by a blue dashed line. Arrows in panel (f) indicate two electron parallel temperature peaks.}
\label{fig:fig4}
\end{figure}
\clearpage

\begin{figure}
\noindent\includegraphics[width=\textwidth]{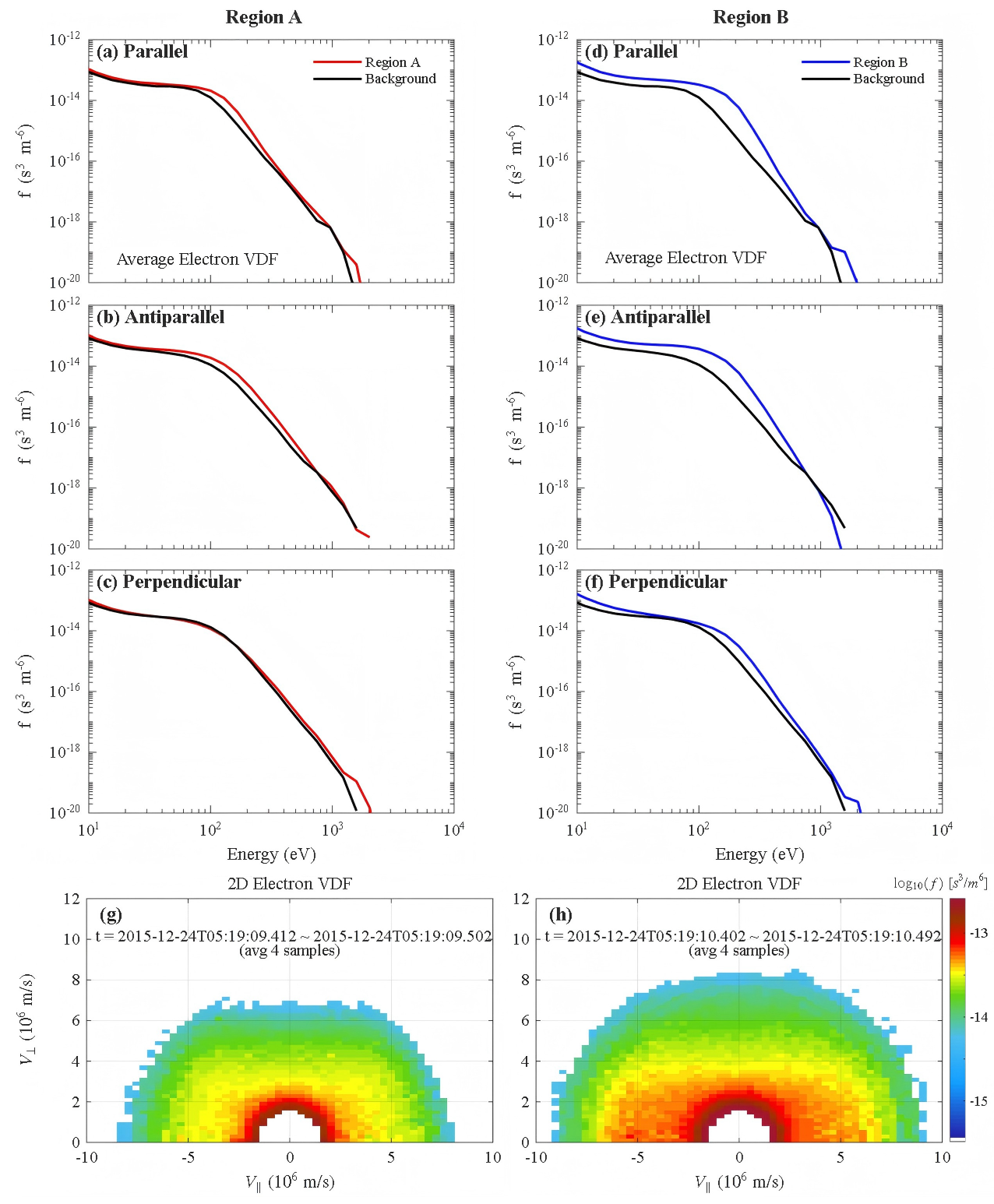}
\caption{Electron energization in the current sheet. Panels (a)–(c) show averaged electron velocity distribution functions (VDFs) measured during the inbound crossing (region A), along the parallel, antiparallel, and perpendicular directions. Panels (d)–(f) show the corresponding averaged VDFs measured during the outbound crossing (region B). Panels (g)–(h) show the 2D electron VDFs in region A and region B, respectively.}
\label{fig:fig5}
\end{figure}
\clearpage

\begin{figure}
\noindent\includegraphics[width=\textwidth]{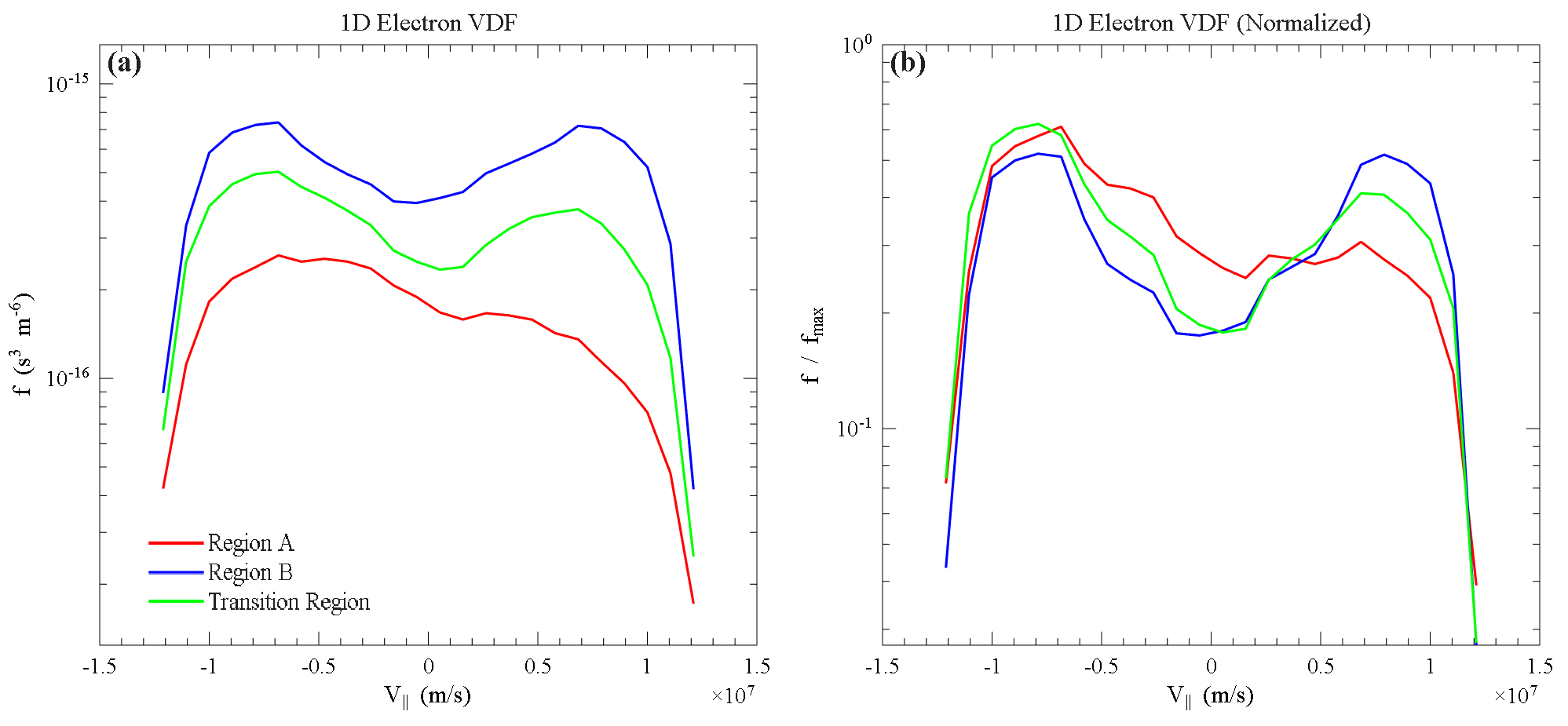}
\caption{1D electron velocity distribution functions in the current sheet. Panel (a) shows 1D electron velocity distribution functions within region A (red curve), region B (blue curve), and the transition region near $\mathbf{B}_{L} \approx 0$ (green curve). Panel (b) shows the normalized results.}
\label{fig:fig6}
\end{figure}
\clearpage

\begin{figure}
\noindent\includegraphics[width=\textwidth]{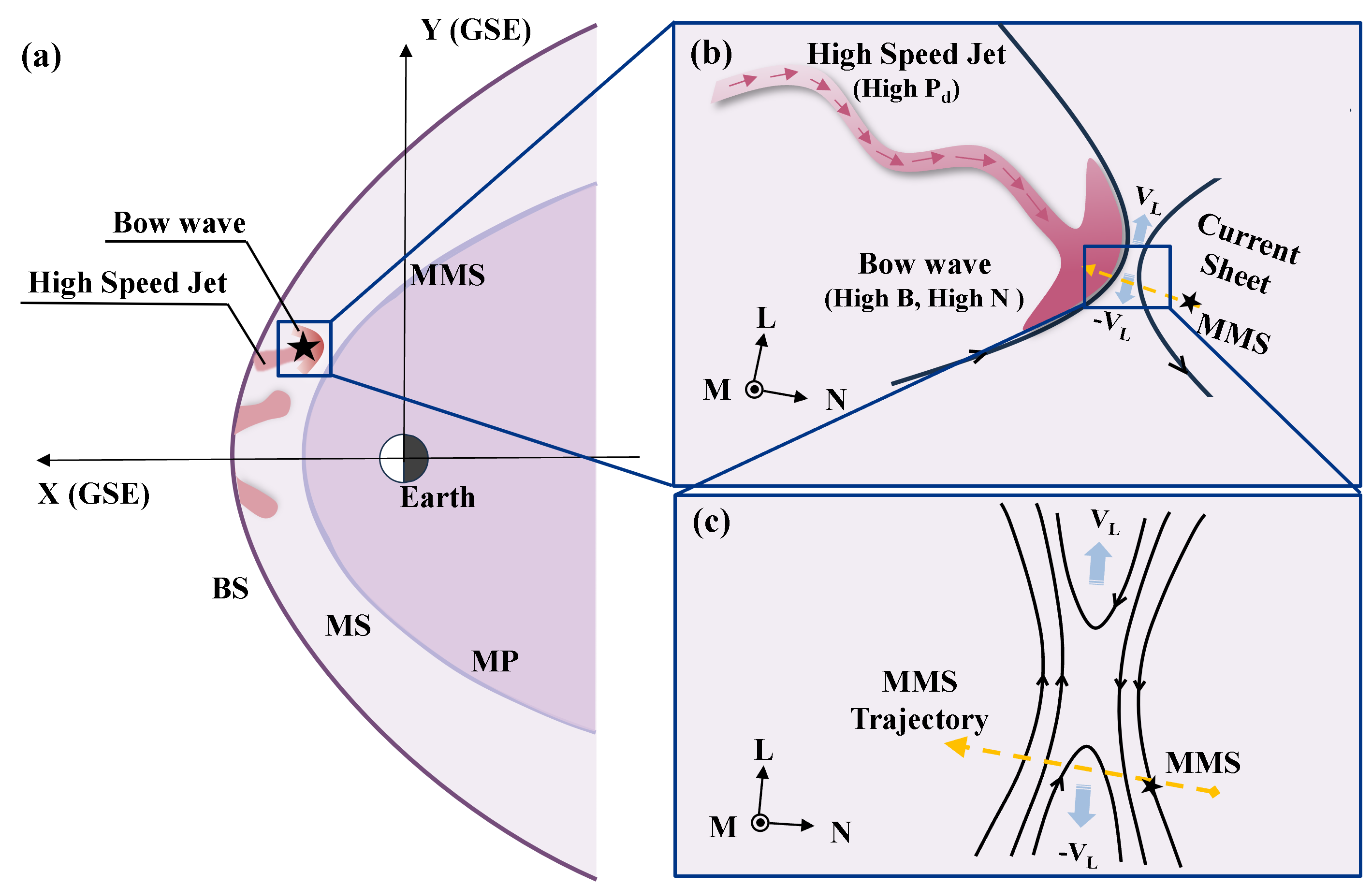}
\caption{(a) Illustration of current sheet induced by HSJs in Earth's magnetosheath. (b) Zoomed-in schematic illustrating a causal sequence in which an HSJ drives a compressional BW. At the BW foot, the resulting compression generates the current sheet. (c) The unique MMS crossing trajectory in this event provides an ideal opportunity to explore the causal link between HSJs and the current sheet.}
\label{fig:fig7}
\end{figure}
\clearpage





\bibliographystyle{unsrtnat}
\bibliography{references}  






\end{document}